\pdfoutput=1
\documentclass[runningheads]{llncs}
\usepackage[T1]{fontenc}
\usepackage{xurl}
\usepackage{amsmath}
\usepackage{booktabs}
\usepackage{graphicx}
\begin{document}
\title{A Lightweight Voice Activity Detection Model for Scene-Aware Cochlear Implant Processing}
\titlerunning{A Lightweight VAD Model for Cochlear Implants}
\author{Kashif Ali\inst{1,2}\orcidID{0009-0000-7291-204X} \and
Garima Verma\inst{3}\orcidID{0009-0002-7117-9936} \and 
Geza Nemeth\inst{1}\orcidID{0000-0002-2311-4858} \and
Paul Oomen\inst{2}\orcidID{0000-0003-3001-4385}}

\authorrunning{K. Ali et al.}
\institute{Budapest University of Technology and Economics (BME), Hungary \and
NEMO Labs Nonprofit Kft, 1137 Budapest, Hungary \and Cologne University of Applied Sciences, Cologne, Germany}
\maketitle
{\renewcommand{\thefootnote}{}\footnotetext{This preprint has not undergone peer review or any post-submission improvements or corrections. The Version of Record of this contribution is published in Speech and Computer (SPECOM 2026), Lecture Notes in Computer Science, Springer, and is available online at \pdfstartlink attr{/Border[0 0 0]} user{/Subtype/Link/A<</S/URI/URI(https://doi.org/10.1007/978-3-032-37870-5_30)>>}\url{https://doi.org/10.1007/978-3-032-37870-5_30}\pdfendlink}}
\begin{abstract}
Cochlear implants (CIs) restore hearing in severe-to-profound sensorineural hearing loss by converting acoustic input into patterns of electrical stimulation delivered to the auditory nerve. Modern CI sound processors increasingly include an automatic scene classification (ASC) system that steers downstream signal-processing modules according to the acoustic environment, integrating over multi-second windows for stability. These ASC systems can benefit from a frame-level voice activity detection (VAD), which supplies a per-frame speech/non-speech decision. The CI sound processor on which a VAD must run imposes severe constraints, typically a few kilobytes (KB) of weight memory and well under one million multiply-accumulate operations per second (MMACs/s). We present a 1{,}309-parameter causal VAD that operates directly on the per-channel envelope signals already produced inside the CI processor, requiring no auxiliary feature extraction. The model has a weight footprint of 1.28~KB at 8-bit integer (INT8) precision and a compute cost of 0.12~MMACs/s, comparable to the per-module budget documented for hearing digital signal processing (DSP)-class processors. Trained by knowledge distillation from a 27 times larger teacher network, it recovers teacher-class accuracy and substantially outperforms two widely-used industry baselines, with the gap widening at adverse signal-to-noise ratios. These results show that frame-level VAD is feasible within a single per-module memory and compute budget, as documented for DSP-class sound processors, alongside the other running modules.

\end{abstract}
\section{Introduction}
\begin{figure}[t]
\centering
\includegraphics[width=\textwidth]{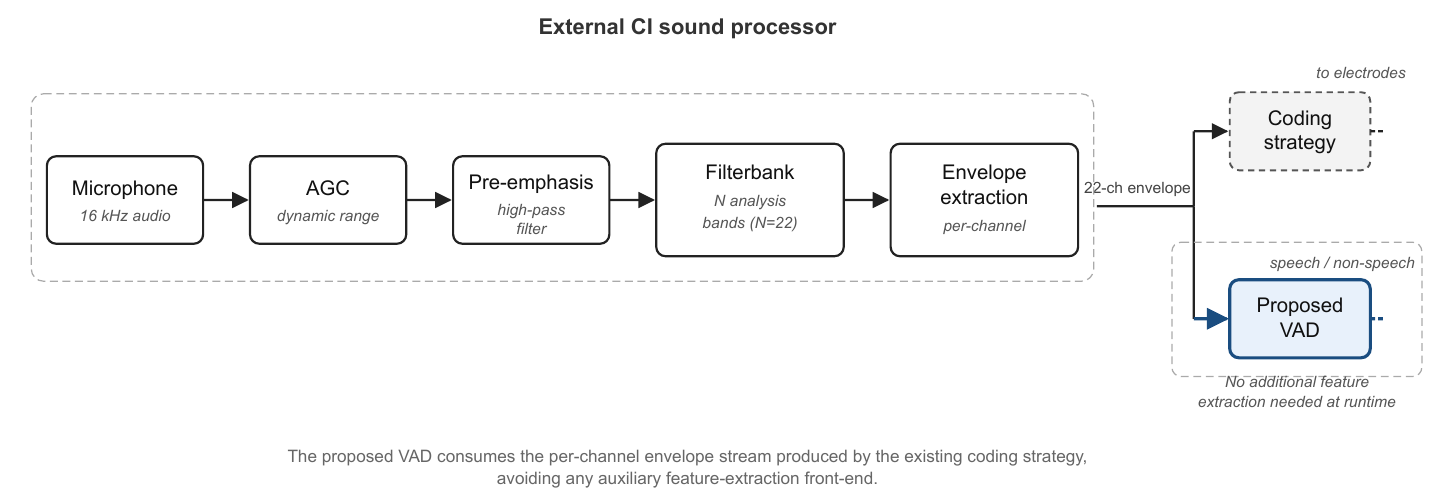}
\caption{Signal-processing chain inside an external CI sound processor. The proposed VAD consumes the per-channel envelopes already produced by the coding strategy, with no additional feature-extraction front end.}
\label{fig:chain}
\end{figure}

Cochlear implants (CIs) are neural prostheses that restore auditory perception in people with severe-to-profound sensorineural hearing loss by directly stimulating the auditory nerve. A CI consists of two components: an externally worn sound processor and an electrode array surgically implanted in the cochlea, connected by a transcutaneous radio-frequency link~\cite{BasicCI}. Almost all the signal processing is done in the external processor, the internal array being little more than a pulse-driven stimulator, the current outputs of which are controlled by the external unit. In the external processor, the audio signal captured by one or more microphones is processed through a series of digital signal processing (DSP) stages: an adaptive gain control (AGC) that compresses the wide acoustic dynamic range into the much narrower electrical dynamic range of the auditory nerve~\cite{AGC}, a high-pass pre-emphasis filter that attenuates strong low-frequency components below $1.2$~kHz, a multi-channel bandpass filterbank that decomposes the signal into \textit{N} analysis bands corresponding to the number of electrodes on the implant (e.g., 22 bands in CI devices by Cochlear Ltd.~\cite{CISignalProcessing}, 16 bands in devices by Advanced Bionics~\cite{CISignalProcessing}, and 12 bands in devices by MED-EL~\cite{CISignalProcessing}), and per-channel envelope extraction that produces the slow-varying amplitude trajectory used to drive electrical stimulation~\cite{CISignalProcessing}. Figure~\ref{fig:chain} shows the resulting signal chain inside an external CI sound processor and the proposed location of the voice activity detection (VAD) model relative to it.

Although CIs regularly achieve high speech intelligibility in quiet environments, there is a steep decline in performance in noisy environments~\cite{Dorman}, and CI listeners require a higher signal-to-noise ratio (SNR) than normal-hearing listeners to achieve similar intelligibility~\cite{Nelson}. The main challenge is that the same processing pipeline cannot be used in all acoustic conditions, e.g., aggressive noise reduction that is useful in a restaurant setting where many people are talking can be highly disturbing when listening to music; narrow forward directionality that is helpful in a face-to-face conversation disables omnidirectional listening to other sources in the environment; and minimal audio processing that preserves naturalness in a quiet surrounding leaves the CI user vulnerable in traffic.

Modern CI sound processors include an automatic scene classification (ASC) system that continuously labels the acoustic environment and directs the downstream DSP pipeline accordingly. The Cochlear Nucleus 8 ships with the automatic scene classifier SCAN 2~\cite{scan2} embedded in SmartSound iQ 2, switching between programs of quiet, speech, speech-in-noise, noise, wind, and music. SCAN 2 is reported to provide improvement in classification accuracy in noisy situations over the previous SCAN~\cite{Mauger}. The Na\'{i}da CI Marvel and Sky CI Marvel sound processors, like AutoSense OS, are based on the original AutoSound, which discriminates between six listening conditions and seamlessly switches between sets of parameters when a transition is detected \cite{AutoSense}. Clinical assessments confirm that ASC translates into quantifiable speech-in-noise gains to CI recipients~\cite{Eichenauer,Buechner}, making scene-aware signal processing the operating norm.

These commercial scene classifiers, however, operate at the scene timescale of seconds rather than at the frame timescale of milliseconds. They are designed to produce stable scene labels with multi-second integration so that downstream DSP modules can switch programs without audible artifacts~\cite{Mauger,Eichenauer}. They cannot deliver a per-frame speech/non-speech decision that is updated at the 10~ms hop rate of the underlying coding strategy. Frame-level VAD, by contrast, supplies precisely that signal: a probability stream at the 100~Hz rate of envelope updates, suitable for per-frame decisions such as envelope-domain gating, speech-onset and speech-offset detection, and speech-priority dynamic range control. Frame-level VAD and scene classification are therefore complementary rather than competing, operating at different timescales of the same scene-aware pipeline. To our knowledge, no openly published frame-level VAD currently exists at the memory and compute scale of a hearing DSP-class processor.

The literature on compact VAD is targeted at microcontroller-class hardware that is one to two orders of magnitude more capable than a hearing DSP-class processor. The classical web real-time communication (WebRTC) VAD is a Gaussian-mixture model that operates on 10/20/30~ms frames at fixed-point precision but degrades sharply under non-stationary noise~\cite{webrtc}. Silero VAD is a pretrained network of about 1.8 million parameters that sets a strong accuracy ceiling at the cost of a memory and compute footprint orders of magnitude larger than can be hosted by an embedded audio processor~\cite{Silero}. To reduce that distance, a number of intentionally small neural VAD systems have been suggested. MarbleNet uses 1-dimensional (1-D) time--channel separable convolutions to reach 88K parameters~\cite{Jia}. ResectNet uses raw-waveform processing and depthwise temporal convolutions to achieve 11.1K parameters and a quantized version of 4.5K parameters trained on the deep noise separation (DNS) challenge corpus~\cite{ResectNet}. SG-VAD is a stochastic-gating knowledge distillation (KD) system that deploys a 7.8K parameter student on the Google speech commands V2 benchmark~\cite{SGVAD}. AtomicVAD is the most aggressive in the number of parameters, reaching an area under the receiver operating characteristic curve of $0.903$ on audio-visual activity (AVA) speech with about 300 trainable parameters by introducing a learnable oscillatory activation function (the generalized growing cosine unit)~\cite{AtomicVAd}. Reported on a Cortex-M4F microcontroller, AtomicVAD's deployed footprint is 74 kilobytes (KB) of Flash and 65~KB of random-access memory (RAM) under 8-bit integer (INT8) representation, dominated by the 64-bin Mel-frequency cepstral coefficient (MFCC) feature-extraction front end. All of these designs target microcontroller-class hardware and assume that the device can host a feature-extraction front end at runtime. Both assumptions break for a VAD module running on a DSP-class processor inside a CI sound processor, where the per-module memory is on the order of a few KB and where the device is already producing perceptually-tuned envelope features that any new module should consume directly.

The general toolkit for shrinking neural networks to embedded scale is well established. KD transfers a large teacher's input--output behavior to a smaller student~\cite{hinton}. Depthwise-separable convolutions reduce per-layer multiply-accumulate cost from $O(C_{\mathrm{in}} \times C_{\mathrm{out}} \times K)$ to $O(C_{\mathrm{in}} \times K + C_{\mathrm{in}} \times C_{\mathrm{out}})$~\cite{Howard,Chollet}, where $C_{\mathrm{in}}$ are the input channels, $C_{\mathrm{out}}$ are the output channels and $K$ is the kernel spatial area. BatchNorm folding rewrites a convolution--BatchNorm pair as a single convolution with absorbed scale and bias, eliminating runtime normalization~\cite{Jacob}. Post-training INT8 quantization reduces weight and activation precision from 32 to 8 bits with $<1$ percentage point (pp) accuracy loss when calibration is performed on a representative input distribution~\cite{Jacob}. These techniques are widely applied in keyword spotting on microcontrollers~\cite{Zhang}, image-recognition deployment~\cite{Howard}, and increasingly in deep speech enhancement on hearing-aid hardware under similar latency constraints~\cite{westhausenLowBitRate2023}.

Public commercial CI sound processors' system-on-chip (SoC) is proprietary and undocumented, making direct deployment evaluation difficult. We instead used the publicly documented Onsemi Ezairo 8310~\cite{ezairo} as a representative target of hearing DSP-class devices. Since the VAD must share on-chip memory and compute with the existing advanced combination encoder (ACE) coding strategy~\cite{ACE_Imp}, AGC, and any other concurrent modules, a reasonable budget per module is on the order of 1--4~KB of weight memory and well under one million multiply-accumulate operations per second (MMACs/s) of compute, with strictly causal operation and an algorithmic latency of the order of one frame.

This paper proposes a 1{,}309-parameter frame-level VAD model designed for a hearing DSP-class processor in CI scene-aware processing pipelines. The proposed model does not require any additional feature extraction, as it operates directly on the per-channel envelope signals already available inside the CI processor. We evaluated the model using the Texas Instruments and Massachusetts Institute of Technology (TIMIT) acoustic-phonetic continuous speech corpus~\cite{TIMIT} mixed with environmental noises from the diverse environments multichannel acoustic noise database (DEMAND)~\cite{DEMAND} and NOISEX-92 \cite{Noisex92}, at $-5$, $0$, and $+5$~dB SNRs, and compared it to three baselines: a same-feature 36{,}577-parameter teacher network developed in-house for this study, the WebRTC VAD model~\cite{webrtc}, and the Silero VAD model~\cite{Silero}. The proposed model was trained with KD from the teacher~\cite{hinton}, and recovered teacher-class accuracy with a 27 times smaller parameter footprint. We additionally verified the deployment-critical properties of streaming/offline equivalence and INT8 post-training quantization tolerance~\cite{Jacob}, and we profiled the model against the documented Ezairo 8310 budget. The envelope-extraction output is a multi-channel, low-rate, perceptually-aligned representation of the input~\cite{ACE_Imp} that any downstream module operating within the processor already has available, so an envelope-consuming VAD inherits a feature representation already optimized to the auditory pathway with no extra feature-extraction cost. All code, trained checkpoints, and result artifacts are available at \url{https://github.com/cimplantanonymus/TinyCiVad}.

\section{Methodology}
\subsection{Proposed Architecture: TinyCIVAD}
\begin{figure}[t]
\centering
\includegraphics[width=\textwidth]{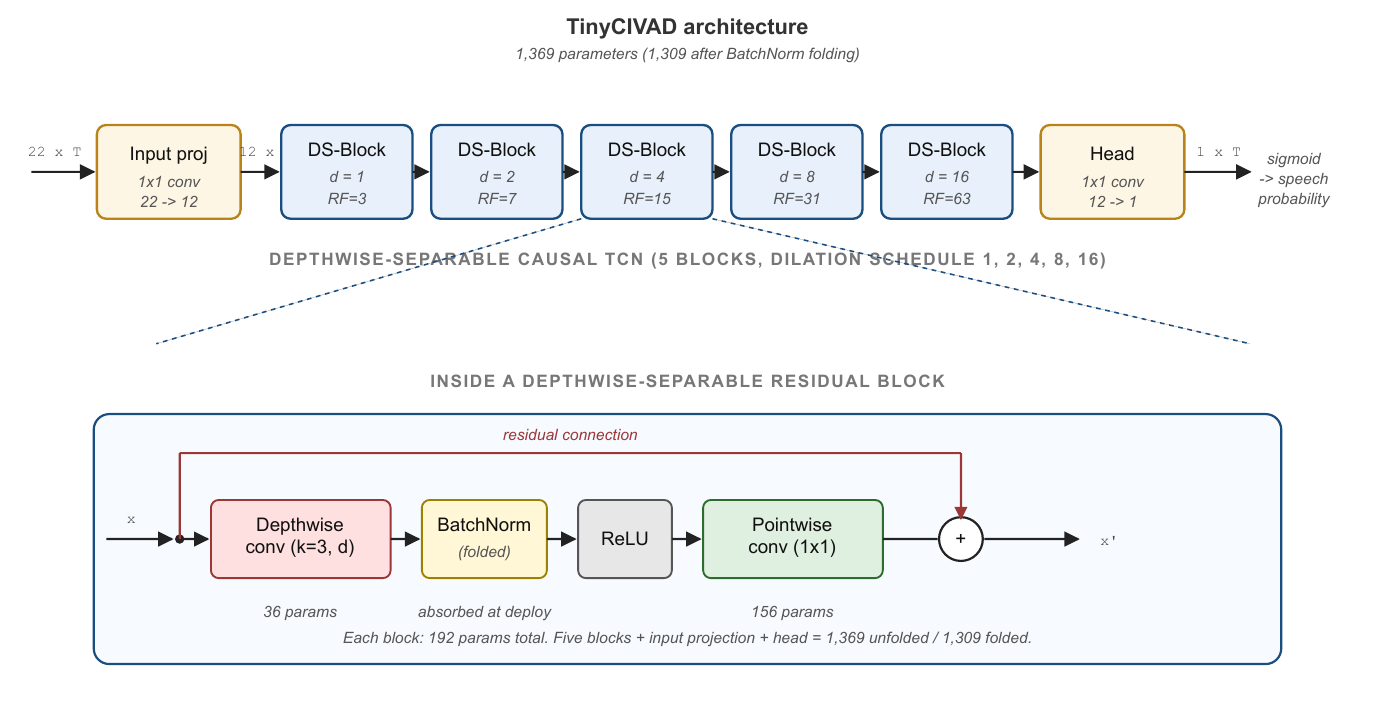}
\caption{TinyCIVAD architecture (top) and the internals of a single depthwise-separable residual block (bottom). Five blocks with dilations $\{1, 2, 4, 8, 16\}$ provide a causal receptive field of 63~frames (630~ms) over the 22-channel envelope input.}
\label{fig:arch}
\end{figure}

TinyCIVAD is a 1-D, fully causal temporal convolutional network (TCN) that is applied directly to the 22-channel envelope stream. It has three parts as shown in Figure~\ref{fig:arch}.

A linear input projection is a $1\times1$ convolution from 22 input channels to a hidden width $H=12$. It puts each frame into the working dimension of the network. The projected stream is then passed through five depthwise-separable causal residual blocks. The four components of each block are: a depthwise causal 1-D convolution with kernel size 3 and dilation $d \in \{1, 2, 4, 8, 16\}$ (one per block, increasing through the stack), BatchNorm with running statistics in evaluation mode, a rectified linear unit (ReLU) activation, and a pointwise $1\times1$ convolution that mixes channels. The block input is added to the pointwise output to form a residual connection, following the standard depthwise-separable design~\cite{Howard,Chollet}. Left-padding each dilated convolution, and discarding the rightmost $(K-1)\times d$ samples of the output, enforces causality so that the receptive field only reaches into past frames. A final $1\times1$ convolution projects the 12 hidden channels to a single logit per frame, and at inference, the logit is passed through a sigmoid to obtain the speech probability.

The dilation schedule $\{1,2,4,8,16\}$ yields an effective causal receptive field of $1+\Sigma_d(2d)=63$ frames, which is equivalent to 630~ms and long enough to capture the phoneme-scale temporal structure, but light enough in terms of the number of parameters. The unfolded model has 1{,}369 trainable parameters across all five blocks plus the input projection and head, while the BatchNorm-folded model (Section~\ref{sec:deploy}) has 1{,}309 trainable parameters.

The teacher network used for KD (Section~\ref{sec:train}) shares the same input representation as the student (22-channel envelopes, 100~Hz frame rate, fully causal). It is a standard (non-depthwise-separable) residual TCN with a $1\times1$ input projection from 22 input channels to a hidden width of 24, followed by ten residual blocks. Each residual block applies two causal 1-D convolutions (kernel size 3, hidden width 24, with BatchNorm and ReLU between them) with exponentially increasing dilations $\{2^0, 2^1, \dots, 2^9\}$, giving a causal receptive field of approximately 2{,}047 frames ($\approx 20$~s). It contains 36{,}577 trainable parameters, about 27 times more than the student, and was developed in-house for this study. The teacher was trained on the same TIMIT/DEMAND/NOISEX-92 mixtures (Section~\ref{sec:data}) with hard binary cross-entropy (BCE) only, the same optimizer settings as the student (Section~\ref{sec:train}), and for 20 epochs, with the lowest-validation-BCE checkpoint retained. It is too large to deploy on a hearing DSP-class processor and is used solely as a soft-target source for distillation.

\subsection{Hardware Target}
\label{sec:hw}
The Onsemi Ezairo 8310 SoC~\cite{ezairo} was used as a deployment reference. It features a CFX (CoolFlux) DSP core running at a default system clock of 15.36~MHz (range 1.28 to 61.44~MHz), a power consumption of less than 0.7~mA at 1.25~V, an low power DSP (LPDSP32) auxiliary signal-processing core, and on-chip program memory divided into modules of a few kilobytes each~\cite{ezairo}. The empirical complexity profile and the accuracy results of TinyCIVAD against this target are given in Section~\ref{sec:hw_compliance}.

\subsection{Voice Dataset and Ground Truth}
\label{sec:data}
We trained and evaluated the proposed model using the voice dataset from the TIMIT acoustic-phonetic continuous speech corpus~\cite{TIMIT}. TIMIT contains 6{,}300 phonetically balanced utterances from 630 native speakers of American English, distributed across the official TRAIN (462 speakers) and TEST (168 speakers) subsets, with time-aligned phone-boundary annotations. We retained the official partition exactly as released, so the speakers used for evaluation are disjoint from those used for training, and held out 20\% of the TRAIN partition as a deterministic validation split for checkpoint selection. We chose TIMIT over CI-clinical sentence corpora such as AZ-Bio~\cite{spahr_azbio_2012} or IEEE sentences~\cite{ieee_sentences_1969} because the focus of this study is the engineering feasibility of a lightweight VAD module rather than CI listener intelligibility: TIMIT is the only widely used corpus that provides time-aligned phonetic boundaries dense enough to derive reliable frame-level speech/non-speech labels at 10~ms resolution, which is the supervision signal our model is trained against. Sentence-level corpora developed for CI listener evaluation lack this alignment and would require either manual annotation or a forced aligner with its own error budget.

Frame-level ground-truth labels were derived from the time-aligned phone boundaries. Each waveform was segmented into 25~ms frames with a 10~ms hop, yielding a 100~Hz frame rate. A frame was labeled as speech if its center fell within any phonetic segment other than silence or pause; specifically, the labels sil, sp, spn, pau, h\#, and epi were treated as non-speech, and all other phone labels as speech. Each utterance was zero-padded to a fixed length of 1{,}500 frames (15~s) at 16~kHz sample rate; 15~s exceeds the longest TIMIT utterance, so no speech content is truncated, and padded frames are excluded from the training loss by a per-utterance valid-length mask (Section~\ref{sec:train}). The corresponding label sequence was padded to match.

\subsection{Noise Mixtures and Test Conditions}
\label{sec:datamix}
The clean TIMIT utterances were combined with environmental noise from two databases: the DEMAND database, which includes 16-channel recordings of real-world acoustic scenes~\cite{DEMAND}, and the NOISEX-92 collection for a multi-talker babble recording~\cite{Noisex92}. Only one channel was kept from each DEMAND recording. To enforce a strict generalization test, the noise types used for training and testing were disjoint. For training and validation, we used seven noise types: the BABBLE recording from NOISEX-92, and DKITCHEN (kitchen), DWASHING (washing machine), OOFFICE (office), PCAFETER (cafeteria), STRAFFIC (traffic), and TBUS (bus) from DEMAND. These include four general acoustic classes: multi-talker babble, domestic interiors, office, and transportation/street, selected to provide a wide range of stationary and non-stationary noise sources for training. A noise type and an SNR were sampled for each clean training utterance. The noise was randomly cropped or looped to the same length as the clean signal, scaled to the target SNR based on average power, and added to the clean signal, which was peak-normalized to prevent clipping.

We used eleven noise types that were completely unseen during training: DLIVING (living room), NFIELD (open field), NPARK (park), NRIVER (riverside), OHALLWAY (hallway), OMEETING (meeting room), PRESTO (restaurant), PSTATION (public transport station), SPSQUARE (public square), TCAR (car interior), and TMETRO (metro) for evaluation. This selection includes the six general categories of scenes that DEMAND has identified (domestic, office, public, transport, street, nature) but excludes any noise type used for training, so that the test performance is not due to memorization. The three SNR levels tested were $-5$, $0$, and $+5$~dB. The TIMIT TRAIN partition contributes $4{,}620$ utterances ($462$ speakers $\times$ $10$ sentences), yielding $4{,}620 \times 3 = 13{,}860$ training mixtures; the TEST partition contributes $1{,}680$ utterances ($168$ speakers $\times$ $10$ sentences), yielding $1{,}680 \times 3 = 5{,}040$ test mixtures. All mixtures are sampled at 16~kHz with frame labels at 10~ms.

\subsection{Cochlear-strategy Envelope Features}
The model runs directly on per-channel envelope signals as they would be generated within the CI sound processor by an ACE coding strategy~\cite{ACE_Imp}. We did not compute a separate feature representation, but rather emulated the Cochlear Ltd.\ 22-channel pipeline: the noisy 16~kHz waveform was processed by a short-time Fourier transform with a 256-sample Hann window and 10~ms hop; channel envelopes were formed by summing magnitudes of fast Fourier transform (FFT) bins within 22 logarithmically spaced bands spanning approximately from 188~Hz to 7.9~kHz~\cite{ACE_Imp}; and the resulting $22\times T$ matrix was peak-normalized per utterance, where $T$ is the time index. This procedure is similar to the spectral analysis stage of an ACE coding strategy, but operates at the same resolution as the coding strategy itself, and generates a representation that the model would receive at deployment time without any auxiliary feature-extraction front-end.

\subsection{Training Procedure}
\label{sec:train}
The model was trained with the DirectML backend in PyTorch on advanced micro devices (AMD) Ryzen consumer hardware. We used the Adam optimizer with a learning rate of $1 \times 10^{-3}$, a mini-batch size of 16, gradient clipping at norm 1.0, and a frame-level BCE loss masked by the per-utterance valid length. If the validation BCE did not improve for three epochs, the learning rate was reduced by $10\times$ using a ReduceLROnPlateau scheduler. Training was conducted for 20 epochs and the checkpoint with the lowest validation BCE was saved.

The KD loss is a combination of hard BCE and a soft-target term based on the temperature of the teacher logits, $t$, and the sigmoid, $\sigma$:
\[ \mathcal{L} = \alpha \cdot \mathcal{L}_{\mathrm{BCE}}(s, y) + (1 - \alpha) \cdot T^2 \cdot \mathcal{L}_{\mathrm{BCE}}\left(\frac{s}{T}, \sigma\left(\frac{t}{T}\right)\right), \]
with $\alpha=0.5$ and $T=2.0$ following standard distillation practice~\cite{hinton}.

\subsection{Deployment Pipeline: BatchNorm Folding and INT8 Quantization}
\label{sec:deploy}
For deployment, we collapsed each depthwise convolution and its following BatchNorm into a single biased convolution. With BatchNorm in evaluation mode, the standard fold rewrites $W \ast u + b$ followed by $\gamma (\cdot - \mu)/\sqrt{\sigma^2 + \epsilon} + \beta$ as a single biased convolution $W' \ast u + b'$ with
\[ W' = W \cdot \frac{\gamma}{\sqrt{\sigma^2 + \epsilon}}, \quad b' = (b - \mu) \cdot \frac{\gamma}{\sqrt{\sigma^2 + \epsilon}} + \beta, \]
applied per channel~\cite{Jacob}. Folding removes the four BatchNorm statistics per depthwise channel ($\gamma$, $\beta$, $\mu$, $\sigma^2$) and absorbs the affine parameters into the depthwise convolution, reducing the trainable parameter count from 1{,}369 to 1{,}309. The folded model is mathematically equivalent to the trained model in evaluation mode; we verified this empirically (Section~\ref{sec:streaming}).

The folded model was then quantized post-training with a symmetric INT8 scheme. Weights were quantized per output channel via $s_W = \max|W| / 127$, and activations were quantized per tensor with scales calibrated on 100 randomly sampled training mixtures (projection input/output, each block's input, depthwise output, pointwise output, residual output, and head input). Quantized tensors were dequantized in line, mimicking the precision of an INT8 deployment with surrounding computation in 32-bit floating point (FP32). The total weight memory of the deployed model is thus $1{,}309 \times 1$~byte $= 1.28$~KB at INT8.

\subsection{Statistical Analysis}
\label{sec:stats}
To support the comparisons in Section~\ref{sec:results}, we computed two statistics on the test-set predictions. First, exact McNemar tests~\cite{mcnemar1947} on frame-level paired decisions at threshold 0.5 between the proposed model and each of \{teacher, Silero, WebRTC, proposed INT8\}, both overall and stratified by SNR. Second, 95\% bootstrap confidence intervals on F1 using utterance-level cluster resampling~\cite{efron1993} with 2{,}000 resamples and a fixed random seed; frames within an utterance are not independent, so we resampled at the utterance level and recomputed F1 from pooled (true-positive, false-positive, false-negative) counts.

\section{Results}
\label{sec:results}
\subsection{INT8 Quantization Cost}
\label{sec:int8}
\begin{table}[!htbp]
    \centering
    \caption{INT8 post-training quantization cost on the proposed model. F1 values are pooled across all valid frames of the 5{,}040-mixture test set; confidence intervals are 95\% utterance-level bootstrap intervals (2{,}000 resamples).}
    \label{table2}
    \setlength{\tabcolsep}{6pt}
    \begin{tabular}{lccr}
        \toprule
        Condition & FP32 F1 [95\% CI] & INT8 F1 [95\% CI] & $\Delta$ (pp) \\
        \midrule
        Overall   & 0.9615 [0.9607, 0.9624] & 0.9569 [0.9560, 0.9578] & $-0.46$ \\
        $-5$~dB     & 0.9545 [0.9528, 0.9561] & 0.9514 [0.9494, 0.9531] & $-0.31$ \\
        $0$~dB      & 0.9617 [0.9603, 0.9632] & 0.9574 [0.9559, 0.9590] & $-0.43$ \\
        $+5$~dB     & 0.9685 [0.9674, 0.9695] & 0.9620 [0.9607, 0.9633] & $-0.65$ \\
        \bottomrule
    \end{tabular}
\end{table}
Table~\ref{table2} reports the per-condition F1 of the BatchNorm-folded model before and after INT8 post-training quantization, alongside 95\% bootstrap confidence intervals and the absolute change in pp. The drop is small and consistent across SNRs: 0.46~pp overall and 0.31~pp at the most adverse $-5$~dB condition. At every SNR, the FP32 CI and the INT8 CI do not overlap, so the quantization cost is statistically resolvable; the corresponding paired McNemar row in Table~\ref{table3} confirms this gap. The practical magnitude is what matters: the INT8 model is within 0.7~pp of the FP32 model in the worst case and retains the SNR-robustness pattern of the FP32 model, namely a positive degradation slope from $-5$ to $+5$~dB. All subsequent comparisons against baselines (Sections~\ref{sec:headline} and~\ref{sec:robustness}) are reported on the FP32 BatchNorm-folded model; the INT8 numbers transfer with the small constant offset documented here.

\subsection{Headline Accuracy Comparison}
\label{sec:headline}
\begin{table}[!htbp]
    \centering
    \caption{Headline test-set comparison. Overall F1 pooled across eleven held-out DEMAND noise types and three SNRs (dB) at decision threshold 0.5; confidence intervals are 95\% utterance-level bootstrap intervals. Memory is reported as INT8 weights; MMACs/s assumed 100~Hz frame rate.}
    \label{table1}
    \setlength{\tabcolsep}{4pt}
    \resizebox{\textwidth}{!}{%
    \begin{tabular}{lrrrc}
        \toprule
        Model & Params & Weight (KB) & MMACs/s & Overall F1 [95\% CI] \\
        \midrule
        WebRTC VAD & -- & -- & -- & 0.9054 [0.9035, 0.9071] \\
        Silero VAD & $\sim$1{,}800{,}000 & $\sim$1{,}800 & $\sim$50M & 0.9334 [0.9312, 0.9356] \\
        Teacher (22-channel) & 36{,}577 & 34.78 & 3.51M & 0.9670 [0.9662, 0.9679] \\
        \midrule
        \textbf{Proposed (folded, KD)} & \textbf{1{,}309} & \textbf{1.28} & \textbf{0.12M} & \textbf{0.9615 [0.9607, 0.9624]} \\
        \bottomrule
    \end{tabular}%
    }
\end{table}

\begin{table}[!htbp]
    \centering
    \caption{Paired McNemar tests on frame-level decisions (threshold 0.5), pooled across all SNRs and noise types. $b$ counts frames where the proposed model is correct and the comparison model is wrong; $c$ counts the reverse. $\Delta\text{acc}$ is accuracy(proposed) $-$ accuracy(comparison), in pp.}
    \label{table3}
    \setlength{\tabcolsep}{6pt}
    \begin{tabular}{lrrrl}
        \toprule
        Comparison (Proposed vs.) & $b$ & $c$ & $\Delta\text{acc}$ (pp) & $p$-value \\
        \midrule
        Teacher (22-channel)  &  25{,}581 & 41{,}387 & $-1.02$ & $< 10^{-249}$ \\
        Silero VAD            & 110{,}806 & 37{,}468 & $+4.74$ & $\ll 10^{-300}$ \\
        WebRTC VAD            & 185{,}590 & 35{,}127 & $+9.73$ & $\ll 10^{-300}$ \\
        Proposed INT8         &  25{,}713 & 12{,}807 & $+0.83$ & $< 10^{-172}$ \\
        \bottomrule
    \end{tabular}
\end{table}
Table~\ref{table1} reports the overall test-set F1, parameter count, weight memory at INT8 precision, and computational cost of the proposed model and three baselines. Each model was evaluated on the same 5{,}040-mixture test set described in Section~\ref{sec:datamix} at a fixed decision threshold of 0.5. The proposed model attains an overall F1 of 0.9615 with a 95\% bootstrap confidence interval of [0.9607, 0.9624], placing it within 0.55~pp of the teacher and 2.81~pp above Silero, 5.61~pp above WebRTC, while using two to four orders of magnitude fewer parameters than its closest competitors. Table~\ref{table3} reports the corresponding paired McNemar tests on frame-level decisions. The discordant-count ratios $b/c$ make the direction of the effect transparent: the proposed model corrects 110{,}806 Silero errors while only 37{,}468 of its own errors are corrected by Silero (a 3.0:1 ratio in favor of the proposed model), and the corresponding ratio against WebRTC is 5.3:1. All p-values bottom out below the double-precision floating-point representable range because of the $\sim$1.55M-frame sample size, so the informative content of the table is the discordant counts and the resulting accuracy differences rather than the p-values themselves; the residual gap to the teacher (proposed loses 1.02~pp of accuracy) is a small price for the 27 times reduction in parameter count.

\subsection{Robustness to SNR and Noise Type}
\label{sec:robustness}
\begin{figure}[!htbp]
\centering
\includegraphics[width=0.95\textwidth]{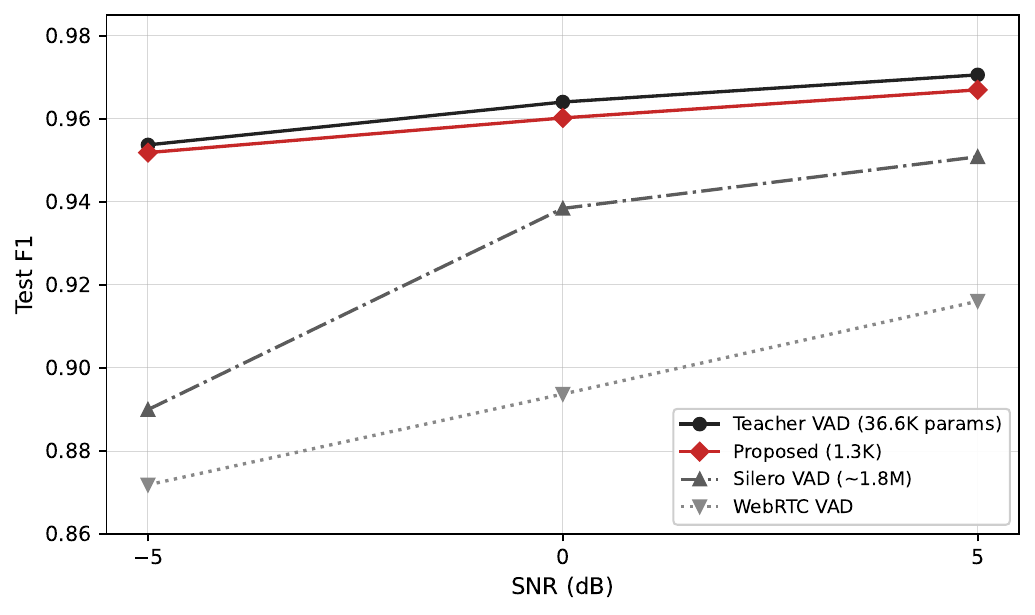}
\caption{Test F1 versus SNR across all baselines. The proposed model tracks the teacher within 0.6~pp at every SNR while exceeding both off-the-shelf baselines by 4--7~pp at the most adverse condition. Vertical bars show 95\% bootstrap confidence intervals.}
\label{fig:per_snr}
\end{figure}

Figure~\ref{fig:per_snr} plots test F1 as a function of SNR for all four systems, and the per-SNR rows of Tables~\ref{table2} and~\ref{table1} give the corresponding numbers with bootstrap confidence intervals. Two patterns are visible. First, the proposed model tracks the teacher within 0.6~pp at every SNR level, and the gap is reasonably stable across the SNR range. Second, the gap to the off-the-shelf baselines widens at adverse SNR: under the worst-case $-5$~dB condition, the proposed model exceeds Silero by 5.32~pp (Silero F1 = 0.9013 [0.8951, 0.9071]) and WebRTC by 6.91~pp (WebRTC F1 = 0.8854 [0.8815, 0.8894]). Across the 10~dB SNR range, the neural detectors (teacher and proposed) degrade by 1.34--1.40~pp, while Silero degrades by 5.36~pp and WebRTC by 4.05~pp. The 95\% bootstrap confidence intervals of the proposed model do not overlap the Silero or WebRTC intervals at any SNR, and the discordant-count direction reported in Table~\ref{table3} is preserved at each SNR (per-SNR breakdown omitted for space), so the gap is not a sampling artifact.

\subsection{Streaming Parity and Latency}
\label{sec:streaming}
Two deployment-critical properties were empirically verified. To verify that streaming inference yields the same offline batch decisions as those in Sections~\ref{sec:headline}--\ref{sec:robustness}, we tested the BatchNorm-folded model on five held-out 1{,}500-frame mixtures, both as a single offline forward pass and as a frame-by-frame streaming session with a ring buffer of size $(K-1)\times d$ samples per dilated layer. The maximum absolute logit difference between offline and streaming inference was $3 \times 10^{-5}$, well below the precision needed to change any decision at threshold 0.5, and the two pipelines yielded identical binary outputs in all 7{,}500 comparisons.

We used an AMD Ryzen 5000-series central processing unit (CPU) to test the single-threaded CPU latency, with 200 warm-up frames followed by 5{,}000 sequential frames. The median per-frame latency is $890~\mu$s (mean $915~\mu$s, p95 $1{,}061~\mu$s, p99 $1{,}358~\mu$s) for the folded model, which is $11.2\times$ real-time at a 100~Hz frame rate. This Ryzen-class baseline is much more capable than the target DSP, but the headroom of more than $11\times$ on commodity hardware provides good evidence that a careful fixed-point implementation on the target DSP would meet the 10~ms per frame deadline with margin.

\subsection{Hardware-Budget Comparison}
\label{sec:hw_compliance}
The weight memory and computation footprint of the proposed model are reported in Table~\ref{table1}; we now compare these against the budget figures for the Ezairo 8310 introduced in Section~\ref{sec:hw}. The folded INT8 model uses 1.28~KB of weight space, the same order of magnitude as the 1--4~KB-per-module figure documented for the Ezairo 8310. Streaming inference needs an additional 0.73~KB of ring-buffer RAM to store the dilated receptive field, resulting in 2.01~KB of per-instance state. The computational cost is 1{,}176 multiply--accumulates per 10~ms frame, or 0.12~MMACs/s at the 100~Hz frame rate, which is about three orders of magnitude less than the per-module budget of a hearing DSP-class processor. These numbers are favorable relative to the documented per-module budget of the Ezairo 8310, but the comparison is based on published budget figures rather than on a measurement on the target hardware; on-chip deployment is required to verify fit under the concurrent operation of other CI signal-processing modules (Section~\ref{sec:limitations}).

\section{Discussion}
Several design choices compound to allow a 1{,}309-parameter detector to remain within 0.55~pp of a teacher network 27 times its size. The 22-channel envelope stream produced by an ACE coding strategy is perceptually relevant by construction: it discards the high-frequency phase and broadband fine structure that dominate noise in raw microphone audio, leaving a low-rate representation in which speech-versus-noise structure is more linearly separable, so the classifier needs only learn a temporal pattern from already meaningful features. The depthwise-separable factorization further separates per-channel temporal modeling from cross-channel mixing, significantly reducing parameter count while preserving the receptive-field properties of a standard TCN. A 63-frame causal receptive field (630~ms of past context) is sufficient to resolve the temporal structure at the phoneme scale. Finally, KD carries per-frame confidence information that hard binary labels cannot, especially at phoneme-internal frames close to silence transitions where the teacher produces graded probabilities; this calibration passes to the student via the temperature-scaled KD loss and yields a low miss rate of 2.48\% at $-5$~dB SNR, the operating condition most relevant to CI deployment, where missed speech frames are unrecoverable downstream while false alarms can be filtered.

A practical deployment benefit follows directly from the model's footprint. Speech-priority noise reduction, beamforming, and adaptive gain stages are computationally heavy and need to run only when speech is actually present. A frame-rate VAD operating at 0.12~MMACs/s can act as a gatekeeper that suppresses these stages during non-speech periods, reducing average power and extending battery life in environments where speech is intermittent. This kind of on-demand gating is exactly the use case that motivates putting a kilobyte-scale detector permanently online: the VAD is cheap enough to run continuously, but the modules it gates are not.

\subsection{Limitations}
\label{sec:limitations}
Four limitations should be stated. First, our evaluation is offline on simulated noisy mixtures rather than on CI hardware; we have not deployed the model on a real research processor. Future work is required to demonstrate that the fixed-point implementation satisfies the 10~ms per frame requirement on the target DSP while other modules run concurrently, and direct on-chip power figures remain unavailable. Second, our training and test data are TIMIT (read American English) with environmental noise; generalization to spontaneous, multilingual, or multi-talker conversational speech needs to be tested on a clinical sentence corpus. Third, our evaluation is purely objective (F1, miss rate, false-alarm rate at the frame level); we did not run CI-vocoded listening tests or recruit CI users, since at this stage the contribution is the lightweight VAD architecture and its accuracy characterization rather than a clinical intelligibility claim. A separate evaluation pairing the proposed VAD with a downstream coding strategy and assessing CI-user speech-in-noise outcomes is the natural next step. Fourth, the 22-channel envelope representation is specific to the Cochlear ACE strategy; re-training will be necessary for the 12-channel (MED-EL) or 16-channel (Advanced Bionics) targets, although we expect the architecture to generalize with only the input projection re-shaped.

\section{Conclusion}
We introduced a 1{,}309-parameter causal VAD that consumes the per-channel envelope features already produced inside a CI sound processor and matches the accuracy of a teacher network 27 times its size to within 0.55~pp, while exceeding the off-the-shelf WebRTC and Silero VAD models by 5.61 and 2.81~pp, respectively, with the gap widening at adverse SNR. The 1.28~KB INT8 weight memory and 0.12~MMACs/s compute cost are comparable to the per-module budget documented for hearing DSP-class processors, and streaming and INT8 deployments are numerically equivalent to the trained model in offline FP32 evaluation. These results indicate that competitive frame-level VAD is realizable within the resource budget of a single CI sound-processor module. The next steps are on-chip deployment under concurrent operation of the existing coding strategy and scene classifier, evaluation on conversational and clinical speech, and re-training of the input projection for the 12-channel (MED-EL) and 16-channel (Advanced Bionics) envelope formats.

\begin{credits}
\subsubsection{\ackname}
This work was supported by the European Union's Horizon Europe research and innovation programme under the Marie Sk\l{}odowska-Curie Doctoral Network ``CherISH: Cochlear Implants and Spatial Hearing -- Enabling Access to the Next Dimension of Hearing'' (Grant Agreement No.~101120054). The authors used a generative AI assistant to polish the manuscript; it was not used as a source of research outcomes, experimental design, results, or analysis.

\subsubsection{\discintname}
The authors have no competing financial or personal interests to declare. The CherISH Doctoral Network includes Cochlear Ltd.\ as a consortium partner; this relationship is disclosed for transparency, although Cochlear Ltd.\ had no role in the study design, the experimental work, the analysis, the interpretation of results, or the decision to publish.
\end{credits}
\bibliographystyle{splncs04}

\begin{thebibliography}{10}
\providecommand{\url}[1]{\texttt{#1}}
\providecommand{\urlprefix}{URL }
\providecommand{\doi}[1]{https://doi.org/#1}

\bibitem{ezairo}
{EZAIRO}+8310,
  \url{https://www.onsemi.com/products/custom-assp/audio-video-assp/audiology-dsp-systems/ezairo+8310}

\bibitem{Silero}
Silero Team, ``Silero VAD: pre-trained enterprise-grade Voice Ac- tiv- ity
  Detector (VAD), Number Detector and Language Classi- fier,''
  https://github.com/snakers4/silero-vad, 2021.

\bibitem{webrtc}
webrtc {Git} repositories - {Git} at {Google},
  \url{https://webrtc.googlesource.com/}

\bibitem{ieee_sentences_1969}
{IEEE} {Recommended} {Practice} for {Speech} {Quality} {Measurements}. IEEE No
  297-1969 pp. 1--24 (Jun 1969). \doi{10.1109/IEEESTD.1969.7405210},
  \url{https://ieeexplore.ieee.org/document/7405210}

\bibitem{scan2}
D1864200 {SCAN} 2 {Design} {Description}. Tech. rep., Cochlear Limited (Apr
  2022)

\bibitem{AutoSense}
Bionics, A.: {AutoSense} {OS}\texttrademark{} 3.0 {Operating} {System}:
  {Allowing} {Marvel} {CI} users to seamlessly connect with the moments they
  love. Tech. rep. (2021),
  \url{https://www.advancedbionics.com/content/dam/advancedbionics/documents/regional/es/seorl-2025/marvel-ci-resources/AutoSense%20OS%20White%20Paper.pdf.coredownload.pdf}

\bibitem{Buechner}
Buechner, A., Bardt, M., Kliesch, S., Lenarz, T., Brendel, M.: Enhancing speech
  perception in challenging acoustic scenarios for cochlear implant users
  through automatic signal processing. Frontiers in Audiology and Otology
  \textbf{2} (Sep 2024). \doi{10.3389/fauot.2024.1456413},
  \url{https://www.frontiersin.org/journals/audiology-and-otology/articles/10.3389/fauot.2024.1456413/full}

\bibitem{Chollet}
Chollet, F.: Xception: {Deep} {Learning} with {Depthwise} {Separable}
  {Convolutions}. In: 2017 {IEEE} {Conference} on {Computer} {Vision} and
  {Pattern} {Recognition} ({CVPR}). pp. 1800--1807. IEEE, Honolulu, HI (Jul
  2017). \doi{10.1109/CVPR.2017.195},
  \url{http://ieeexplore.ieee.org/document/8099678/}

\bibitem{CISignalProcessing}
Dhanasingh, A., Hochmair, I.: Signal processing \& audio processors. Acta
  Oto-Laryngologica  \textbf{141},  106--134 (Mar 2021).
  \doi{10.1080/00016489.2021.1888504}

\bibitem{Dorman}
Dorman, M.F., Gifford, R.H.: Speech {Understanding} in {Complex} {Listening}
  {Environments} by {Listeners} {Fit} {With} {Cochlear} {Implants}. Journal of
  Speech, Language, and Hearing Research : JSLHR  \textbf{60}(10),  3019--3026
  (Oct 2017). \doi{10.1044/2017_JSLHR-H-17-0035},
  \url{https://pmc.ncbi.nlm.nih.gov/articles/PMC5945071/}

\bibitem{efron1993}
Efron, B., Tibshirani, R.: An {Introduction} to the {Bootstrap}. Chapman and
  Hall/CRC, 0 edn. (May 1994). \doi{10.1201/9780429246593},
  \url{https://www.taylorfrancis.com/books/9781000064988}

\bibitem{Eichenauer}
Eichenauer, A., Baumann, U., St\"over, T., Weissgerber, T.: Interleaved
  {Acoustic} {Environments}: {Impact} of an {Auditory} {Scene} {Classification}
  {Procedure} on {Speech} {Perception} in {Cochlear} {Implant} {Users}. Trends
  in Hearing  \textbf{25},  23312165211014118 (2021).
  \doi{10.1177/23312165211014118}

\bibitem{TIMIT}
Garofolo, J., Lamel, L., Fisher, W., Fiscus, J., Pallett, D., Dahlgren, N.: The
  {DARPA} {TIMIT} {Acoustic}-{Phonetic} {Continuous} {Speech} {Corpus} {CDROM}.
  NTIS order number PB91-100354  (Jan 1993)

\bibitem{hinton}
Hinton, G., Vinyals, O., Dean, J.: Distilling the {Knowledge} in a {Neural}
  {Network} (Mar 2015). \doi{10.48550/arXiv.1503.02531},
  \url{http://arxiv.org/abs/1503.02531}, arXiv:1503.02531 [stat]

\bibitem{Howard}
Howard, A.G., Zhu, M., Chen, B., Kalenichenko, D., Wang, W., Weyand, T.,
  Andreetto, M., Adam, H.: {MobileNets}: {Efficient} {Convolutional} {Neural}
  {Networks} for {Mobile} {Vision} {Applications} (Apr 2017).
  \doi{10.48550/arXiv.1704.04861}, \url{http://arxiv.org/abs/1704.04861},
  arXiv:1704.04861 [cs]

\bibitem{Jacob}
Jacob, B., Kligys, S., Chen, B., Zhu, M., Tang, M., Howard, A., Adam, H.,
  Kalenichenko, D.: Quantization and {Training} of {Neural} {Networks} for
  {Efficient} {Integer}-{Arithmetic}-{Only} {Inference}. In: 2018 {IEEE}/{CVF}
  {Conference} on {Computer} {Vision} and {Pattern} {Recognition}. pp.
  2704--2713 (Jun 2018). \doi{10.1109/CVPR.2018.00286},
  \url{https://ieeexplore.ieee.org/document/8578384/}, iSSN: 2575-7075

\bibitem{Jia}
Jia, F., Majumdar, S., Ginsburg, B.: {MarbleNet}: {Deep} {1D} {Time}-{Channel}
  {Separable} {Convolutional} {Neural} {Network} for {Voice} {Activity}
  {Detection}. pp. 6818--6822 (Jun 2021).
  \doi{10.1109/ICASSP39728.2021.9414470}

\bibitem{ResectNet}
K\"op\"ukl\"u, O., Taseska, M.: {ResectNet}: {An} {Efficient}
  {Architecture} for {Voice} {Activity} {Detection} on {Mobile} {Devices}. In:
  Interspeech 2022. pp. 5363--5367. ISCA (Sep 2022).
  \doi{10.21437/Interspeech.2022-820},
  \url{https://www.isca-archive.org/interspeech_2022/kopuklu22_interspeech.html}

\bibitem{Mauger}
Mauger, S.J., Warren, C.D., Knight, M.R., Goorevich, M., Nel, E.: Clinical
  evaluation of the {Nucleus} 6 cochlear implant system: performance
  improvements with {SmartSound} {iQ}. International Journal of Audiology
  \textbf{53}(8),  564--576 (Aug 2014). \doi{10.3109/14992027.2014.895431}

\bibitem{mcnemar1947}
McNemar, Q.: Note on the sampling error of the difference between correlated
  proportions or percentages. Psychometrika  \textbf{12}(2),  153--157 (Jun
  1947). \doi{10.1007/BF02295996}, \url{https://doi.org/10.1007/BF02295996}

\bibitem{Nelson}
Nelson, P.B., Jin, S.H., Carney, A.E., Nelson, D.A.: Understanding speech in
  modulated interference: cochlear implant users and normal-hearing listeners.
  The Journal of the Acoustical Society of America  \textbf{113}(2),  961--968
  (Feb 2003). \doi{10.1121/1.1531983}

\bibitem{ACE_Imp}
Nogueira, W., B{\"u}chner, A., Lenarz, T., Edler, B.: A {Psychoacoustic}
  ``{NofM}''-{Type} {Speech} {Coding} {Strategy} for {Cochlear} {Implants}.
  EURASIP J. Adv. Sig. Proc.  \textbf{2005},  3044--3059 (Nov 2005).
  \doi{10.1155/ASP.2005.3044}

\bibitem{AtomicVAd}
Soto-Vergel, A.J., Sankaran, P., Velez, J.C., Amaya-Mier, R., Ramirez-Rios, D.:
  {AtomicVAD}: {A} tiny voice activity detection model for efficient inference
  in intelligent {IoT} systems. Internet of Things  \textbf{35},  101822 (Jan
  2026). \doi{10.1016/j.iot.2025.101822},
  \url{https://www.sciencedirect.com/science/article/pii/S2542660525003361}

\bibitem{spahr_azbio_2012}
Spahr, A.J., Dorman, M.F., Litvak, L.M., Van~Wie, S., Gifford, R.H., Loizou,
  P.C., Loiselle, L.M., Oakes, T., Cook, S.: Development and validation of the
  {AzBio} sentence lists. Ear and Hearing  \textbf{33}(1),  112--117 (2012).
  \doi{10.1097/AUD.0b013e31822c2549}

\bibitem{AGC}
St{\"o}bich, B., Zierhofer, C.M., Hochmair, E.S.: Influence of {Automatic}
  {Gain} {Control} {Parameter} {Settings} on {Speech} {Understanding} of
  {Cochlear} {Implant} {Users} {Employing} the {Continuous} {Interleaved}
  {Sampling} {Strategy}. Ear and Hearing  \textbf{20}(2), ~104 (Apr 1999),
  \url{https://journals.lww.com/ear-hearing/abstract/1999/04000/influence_of_automatic_gain_control_parameter.2.aspx}

\bibitem{SGVAD}
Svirsky, J., Lindenbaum, O.: {SG}-{VAD}: {Stochastic} {Gates} {Based} {Speech}
  {Activity} {Detection}. In: {ICASSP} 2023 - 2023 {IEEE} {International}
  {Conference} on {Acoustics}, {Speech} and {Signal} {Processing} ({ICASSP}).
  pp.~1--5 (Jun 2023). \doi{10.1109/ICASSP49357.2023.10096938},
  \url{https://ieeexplore.ieee.org/document/10096938}, iSSN: 2379-190X

\bibitem{DEMAND}
Thiemann, J., Ito, N., Vincent, E.: The {Diverse} {Environments}
  {Multi}-{Channel} {Acoustic} {Noise} {Database} ({DEMAND}): {A} database of
  multichannel environmental noise recordings. The Journal of the Acoustical
  Society of America  \textbf{133}, ~3591 (May 2013). \doi{10.1121/1.4806631}

\bibitem{Noisex92}
Varga, A., Steeneken, H.J.M.: Assessment for automatic speech recognition:
  {II}. {NOISEX}-92: {A} database and an experiment to study the effect of
  additive noise on speech recognition systems. Speech Communication
  \textbf{12}(3),  247--251 (Jul 1993). \doi{10.1016/0167-6393(93)90095-3},
  \url{https://www.sciencedirect.com/science/article/pii/0167639393900953}

\bibitem{westhausenLowBitRate2023}
Westhausen, N.L., Meyer, B.T.: Low {Bit} {Rate} {Binaural} {Link} for
  {Improved} {Ultra} {Low}-{Latency} {Low}-{Complexity} {Multichannel} {Speech}
  {Enhancement} in {Hearing} {Aids}. In: 2023 {IEEE} {Workshop} on
  {Applications} of {Signal} {Processing} to {Audio} and {Acoustics}
  ({WASPAA}). pp.~1--5 (Oct 2023). \doi{10.1109/WASPAA58266.2023.10248154},
  \url{https://ieeexplore.ieee.org/document/10248154}, iSSN: 1947-1629

\bibitem{BasicCI}
Wilson, B.S., Dorman, M.F.: Cochlear implants: {A} remarkable past and a
  brilliant future. Hearing Research  \textbf{242}(1),  3--21 (Aug 2008).
  \doi{10.1016/j.heares.2008.06.005},
  \url{https://www.sciencedirect.com/science/article/pii/S0378595508001251}

\bibitem{Zhang}
Zhang, Y., Suda, N., Lai, L., Chandra, V.: Hello {Edge}: {Keyword} {Spotting}
  on {Microcontrollers} (Nov 2017), \url{https://arxiv.org/abs/1711.07128v3}

\end{thebibliography}

\end{document}